\documentclass[conference]{IEEEtran}
\usepackage{graphicx}
\usepackage{amsmath,amssymb}
\usepackage{booktabs}
\usepackage{array}
\usepackage{multirow}
\usepackage{cite}

\title{Technical Report: Stock Price Prediction Using a Pre-trained GPT2 Model}
\author{
\IEEEauthorblockN{Ryosuke Mori}
\IEEEauthorblockA{
\textit{Doshisha University} \\
Kyoto, Japan \\
ctwn0135@mail4.doshisha.ac.jp
}
\and
\IEEEauthorblockN{Naoki Sato}
\IEEEauthorblockA{
\textit{Doshisha University} \\
Kyoto, Japan \\
naokisato12040207@gmail.com
}
\and
\IEEEauthorblockN{Paulo Cayanan}
\IEEEauthorblockA{
\textit{École Centrale de Lille} \\
Lille, France \\
paulo.cayanan@centrale.centralelille.fr
}
\and
\IEEEauthorblockN{Kélian PONS}
\IEEEauthorblockA{
\textit{École Centrale de Lille} \\
Lille, France \\
kelian.pons@centrale.centralelille.fr
}
\and
\IEEEauthorblockN{Miho Ohsaki}
\IEEEauthorblockA{
\textit{Doshisha University} \\
Kyoto, Japan \\
mohsaki@mail.doshisha.ac.jp
}
\and
\IEEEauthorblockN{Kimiaki Shirahama}
\IEEEauthorblockA{
\textit{Doshisha University} \\
Kyoto, Japan \\
kshiraha@mail.doshisha.ac.jp
}
}

\date{}

\begin{document}
\maketitle

\begin{abstract}
Stock price prediction is an important but challenging task because financial time series are highly noisy and nonlinear. Recently, pretrained language models have attracted attention not only in natural language processing but also in time series forecasting, as they may acquire general sequence modeling abilities through large-scale pretraining. In this study, we investigate the applicability of a pretrained GPT-2-based model to stock price prediction using the Nikkei 225 index. Following the Frozen Pretrained Transformer framework, most pretrained GPT-2 parameters are kept frozen, while only a limited number of trainable components are updated.

However, predicting the numerical closing price and predicting whether it will be higher or lower than the opening price are related but distinct tasks, and high regression accuracy does not necessarily imply accurate directional prediction. To address this issue, this study extends the learning objective by introducing a direction-aware multi-task loss that jointly considers closing price regression and price movement direction classification. Furthermore, to evaluate whether the predicted direction can be translated into trading-oriented performance, we conduct a simplified trading simulation based on same-day trading from the opening price to the closing price.

The experimental results show the effectiveness of the proposed GPT-2-based method in comparison with representative time series forecasting models, namely LSTM and PatchTST. In addition, it is empirically shown that using the target day’s opening price yields strong performance for same-day closing price prediction, while additionally using OHLC features and technical indicators does not necessarily improve performance.
\end{abstract}

\begin{IEEEkeywords}
stock price prediction, GPT-2, Frozen Pretrained Transformer, multi-task learning, trading simulation
\end{IEEEkeywords}

\section{Introduction}
Stock price prediction has long been an important research topic in both finance and machine learning because of its practical value and inherent difficulty. Traditional statistical models, such as autoregressive integrated moving average (ARIMA), have been widely applied to stock price prediction \cite{ref1}. Later, deep learning models, including recurrent neural networks (RNNs) and long short-term memory (LSTM) networks, were introduced to better capture nonlinear temporal dependencies in financial data \cite{ref2,ref3,ref4,ref5}. More recently, Transformer-based architectures have attracted increasing attention due to their strong ability to model long-range dependencies and their success in a wide range of sequence modeling tasks \cite{ref6}.

Following the success of pretrained Large Language Models (LLMs) in natural language processing, recent studies have begun to explore whether LLMs can also be transferred to numerical time series forecasting. The rationale behind this approach is that LLMs pretrained on massive Web-scale data may acquire general-purpose sequence reasoning capabilities, such as recognizing periodicity, trends, and distributional shifts, which can be useful beyond natural language processing. In particular, the Frozen Pretrained Transformer (FPT) framework has emerged as a promising approach for adapting LLMs to time series forecasting. In this framework, most pretrained parameters are kept fixed, while only a limited number of model components are updated for the target task \cite{ref7}. Although this framework has shown potential in time series applications, its effectiveness for stock price prediction has not yet been sufficiently examined.

In stock price prediction, however, numerical prediction accuracy alone is not always sufficient. Even when the predicted closing price is close to the actual closing price, the predicted direction of daily price movement may be incorrect. Since trading decisions often depend on whether the closing price is expected to be higher or lower than the opening price, it is important to evaluate not only regression accuracy but also Direction Matching Accuracy (DMA). To address this issue, this study extends the learning objective by introducing a direction-aware multi-task loss that jointly considers closing price regression and price movement direction classification.

In addition, regression and direction-based metrics do not directly indicate whether the predictions are useful from a trading perspective. Therefore, this study implements a simplified trading simulation as an additional evaluation metric. In this simulation, a position is opened at the opening price and closed at the closing price of the same trading day, allowing us to evaluate whether the predicted direction can lead to trading-oriented performance.

The remainder of this paper is organized as follows. Section II reviews related work on stock price prediction, time series forecasting, and pretrained LLM approaches. Section III describes the proposed methodology, including data processing, the FPT framework, and the proposed direction-aware multi-task loss. Section IV presents the experimental setup, including the dataset, compared models, hyperparameter settings, and evaluation metrics. Section V reports the results and discussion. Finally, Section VI concludes the paper and outlines future work.

\section{Related Work}
Stock price prediction using deep learning has been actively studied because financial markets are complex and nonlinear systems influenced by many factors \cite{ref2,ref3,ref4,ref5}. In particular, Long Short-Term Memory (LSTM) is one of the most widely used deep learning models for stock price prediction, because of the ability to learn long-term dependencies in sequential data \cite{ref8}.

Transformer-based models have also been applied to time series forecasting. Transformers can efficiently capture dependencies across an entire sequence through the self-attention mechanism and have achieved strong performance in the field of natural language processing \cite{ref6}. Motivated by this success, an increasing number of studies have explored their application to time series data. Representative examples include Informer and PatchTST \cite{ref10,ref11}.

In addition, the application of LLMs to time series forecasting and stock prediction has recently attracted increasing attention \cite{ref12,ref13}. In particular, GPT-2, which was originally pretrained for natural language processing tasks, has been explored for numerical time series forecasting by leveraging its sequence modeling capability. Such an approach is interesting in that it transfers the representational power acquired through pretraining to a different domain. More broadly, the integration of textual and numerical information has also been explored in stock prediction and time series analysis \cite{ref12,ref13}. However, in stock price prediction, it still remains necessary to further examine how effective such pretrained models are compared with conventional time series forecasting methods and Transformer-based models.

This study evaluates a GPT-2-based stock price forecasting approach in the FPT framework and compares it with representative forecasting models, namely LSTM and PatchTST, under comparable experimental conditions. Through this comparison, we examine the predictive performance and practical utility of the pretrained LLM approach while also clarifying the role of technical indicators and multivariate input features.

\section{Methodology}
Fig. 1 illustrates an overview of our GPT-2-based stock price prediction framework. Specifically, a model is tasked to predict the closing price of the Nikkei 225 index for a target trading day, using historical market information and the target day’s opening price. As shown in Fig. 1, the proposed framework consists of six main processes. In Step 1, historical Nikkei 225 OHLC (Open, High, Low, Close) data are prepared as the basic market information. The dataset consists of daily open, high, low, and close prices from January 4, 1989 to February 20, 2026. In Step 2, technical indicators are constructed from the OHLC data to represent market momentum, trend strength, overbought and oversold conditions, and price-level information. In Step 3, the data are preprocessed before model training. Missing values caused by technical indicator calculation are removed, the dataset is split chronologically into training, validation, and test sets, and input sequences are constructed using a sliding window. In Step 4, the preprocessed input sequence is fed into the GPT-2-based prediction model. Following the FPT framework, most pretrained parameters are kept frozen, while a limited number of components are trained for the stock price prediction task. In Steps 5 and 6, the predicted closing price of the target trading day is evaluated using RMSE, $R^2$, DMA, and a simplified trading simulation. RMSE and $R^2$ measure numerical prediction accuracy, while DMA and trading simulation results evaluate directional and trading-oriented performance.

\begin{figure*}[t]
\centering
\includegraphics[width=0.95\textwidth]{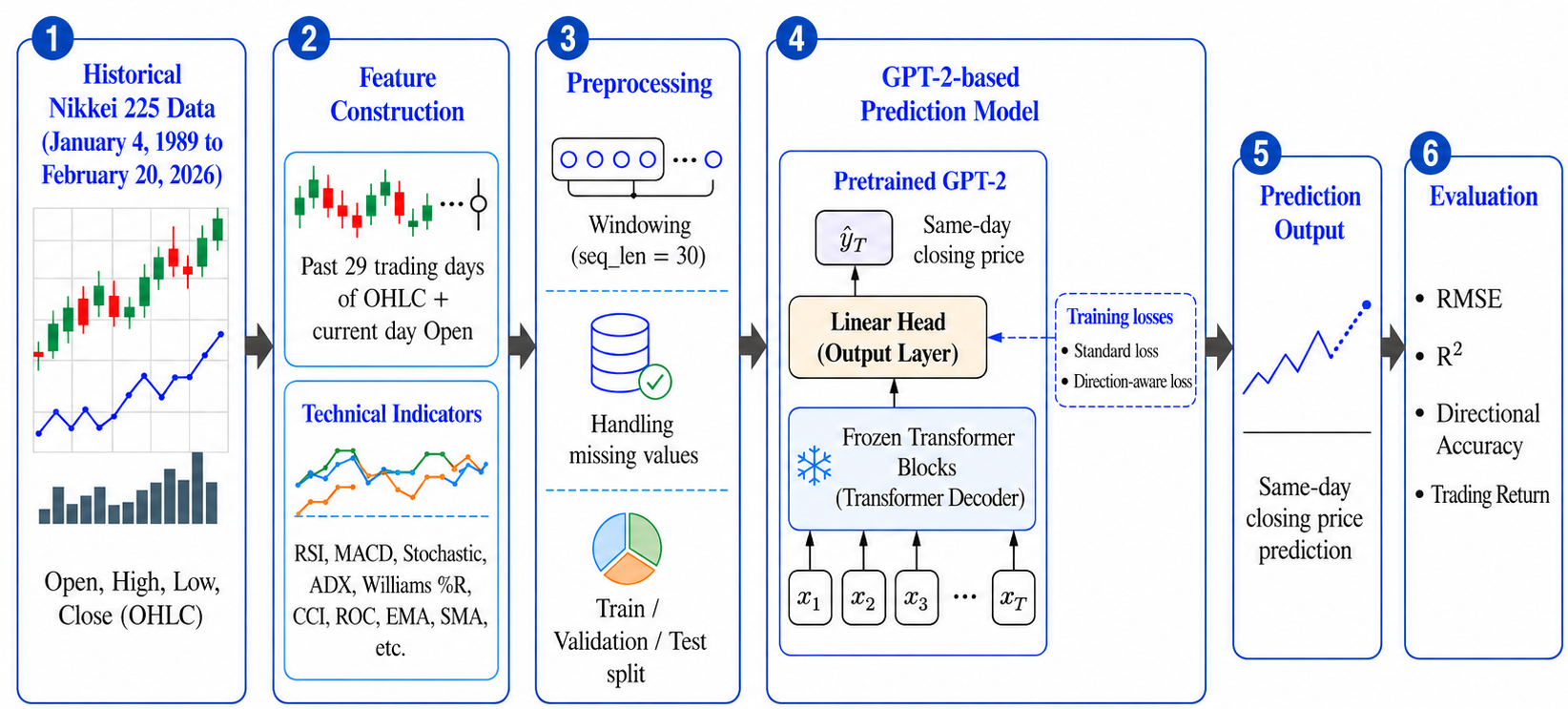}
\caption{Overview of the proposed stock prediction framework.}
\label{fig:overview}
\end{figure*}

\subsection{Data Processing}
The input data are constructed from daily OHLC values and technical indicators derived from them. In this study, three input feature settings are considered: First, the Open-only setting is used to evaluate the predictive ability of the simplest price information. Second, the OHLC setting introduces the daily price structure consisting of opening, high, low, and closing prices.

Last, the OHLC with technical indicators setting further incorporates features that represent momentum, trend strength, overbought and oversold conditions, and support and resistance levels. The selected indicators are based on widely used technical analysis methods in financial markets \cite{ref14}. Table I summarizes the indicators and their roles. More detailed definitions of these indicators can be found in \cite{ref14}. The input consists of 30 features in total: the four original OHLC features and 26 technical-indicator features. These features are used to examine whether additional technical information improves same-day closing price prediction. These derived features are computed by referring to a fixed number of past trading days for each date. Therefore, the earliest rows, for which sufficient past observations are not available, contain missing values and are removed before constructing the input sequences.

Since the high, low, and closing prices of the target day are not available at prediction time, only the opening price of the target day is retained. For the target day, all features that require the high, low, or closing price of that day, including technical indicators computed from them, are masked.

\begin{table*}[t]
\caption{BRIEF DESCRIPTIONS OF TECHNICAL INDICATORS USED IN THIS STUDY}
\label{tab:indicators}
\centering
\begin{tabular}{lcl}
\toprule
Indicator & No. of Features & Description \\
\midrule
Relative Strength Index (RSI) & 1 & Measures the momentum of recent price increases and decreases. \\
Stochastic Oscillator & 2 & Represents the position of the closing price within the recent high--low range. \\
Stochastic RSI & 2 & Represents the position of RSI within its recent range to capture sensitive momentum changes. \\
MACD & 3 & Captures trend direction and changes using short- and long-term moving averages. \\
ADX & 3 & Measures trend strength, together with positive and negative directional movement. \\
Williams \%R & 1 & Indicates whether the price is near the recent high or low range. \\
CCI & 1 & Measures the deviation of the typical price from its moving average. \\
Ultimate Oscillator & 1 & Combines buying pressure over multiple time periods to capture momentum. \\
ROC & 1 & Measures the percentage change in price relative to a previous price. \\
EMA and SMA & 2 & Smooth price fluctuations and represent trend information. \\
Bull Power and Bear Power & 2 & Measure buyer and seller strength relative to a moving average. \\
Pivot and Support/Resistance Levels & 7 & Represent central, support, and resistance price levels. \\
\midrule
Total technical-indicator features & 26 & \\
\bottomrule
\end{tabular}
\end{table*}

\subsection{Frozen Pretrained Transformer}
Fig. 2 illustrates the architecture of the GPT-2-based stock prediction model under the multivariate input setting. Since GPT-2 was originally designed to process embedded token representations rather than numerical time series values, the input market data must first be transformed into a representation compatible with GPT-2. To this end, feature scaling is applied to make the input features and the target variable comparable in scale. Each variable is standardized as follows:
\begin{equation}
x' = \frac{x-\mu}{\sigma},
\end{equation}
where $\mu$ and $\sigma$ denote the mean and standard deviation computed from the training data, respectively.

The scaled input sequence is then converted into an embedded representation. In this study, the embedded time series representation is aligned with the hidden dimension of the pretrained GPT-2 backbone. When zero-padding is used, zeros are appended to the feature dimension until the representation matches the embedding dimension required by GPT-2. This enables the numerical time series representation to be processed as input embeddings by the pretrained Transformer blocks.

After this input transformation, the aligned sequence is combined with positional embeddings and fed into the pretrained Transformer blocks of GPT-2. The positional embeddings provide information about the temporal order of the input sequence, which is essential for time series forecasting. The Transformer blocks then process the sequence using self-attention mechanisms, allowing GPT-2 to capture temporal dependencies and relationships among different parts of the input sequence.

A key characteristic of the FPT framework is that most pretrained Transformer parameters are frozen during training. In this implementation, the attention layers, token embeddings, and most Transformer block parameters are kept fixed. The trainable parameters inside GPT-2 are limited to the positional embeddings and layer normalization parameters. This setting reduces the number of trainable parameters while allowing GPT-2 to utilize the sequence modeling ability acquired during language model pretraining.

The output linear layer maps the GPT-2 output representation back to the forecasting dimension. The output representation produced by GPT-2 is then passed to the final linear prediction layer to estimate the normalized closing price of the target trading day. Because the model is trained on standardized values, the predicted value is initially obtained in the normalized scale. During evaluation, this predicted closing price is transformed back to the original price scale using the inverse transformation based on the target-variable normalization statistics.

Thus, the pretrained GPT-2 backbone mainly serves as a frozen sequence modeling module, while the lightweight task-specific components adapt GPT-2 to the target stock price prediction task.

\begin{figure*}[t]
\centering
\includegraphics[width=0.95\textwidth]{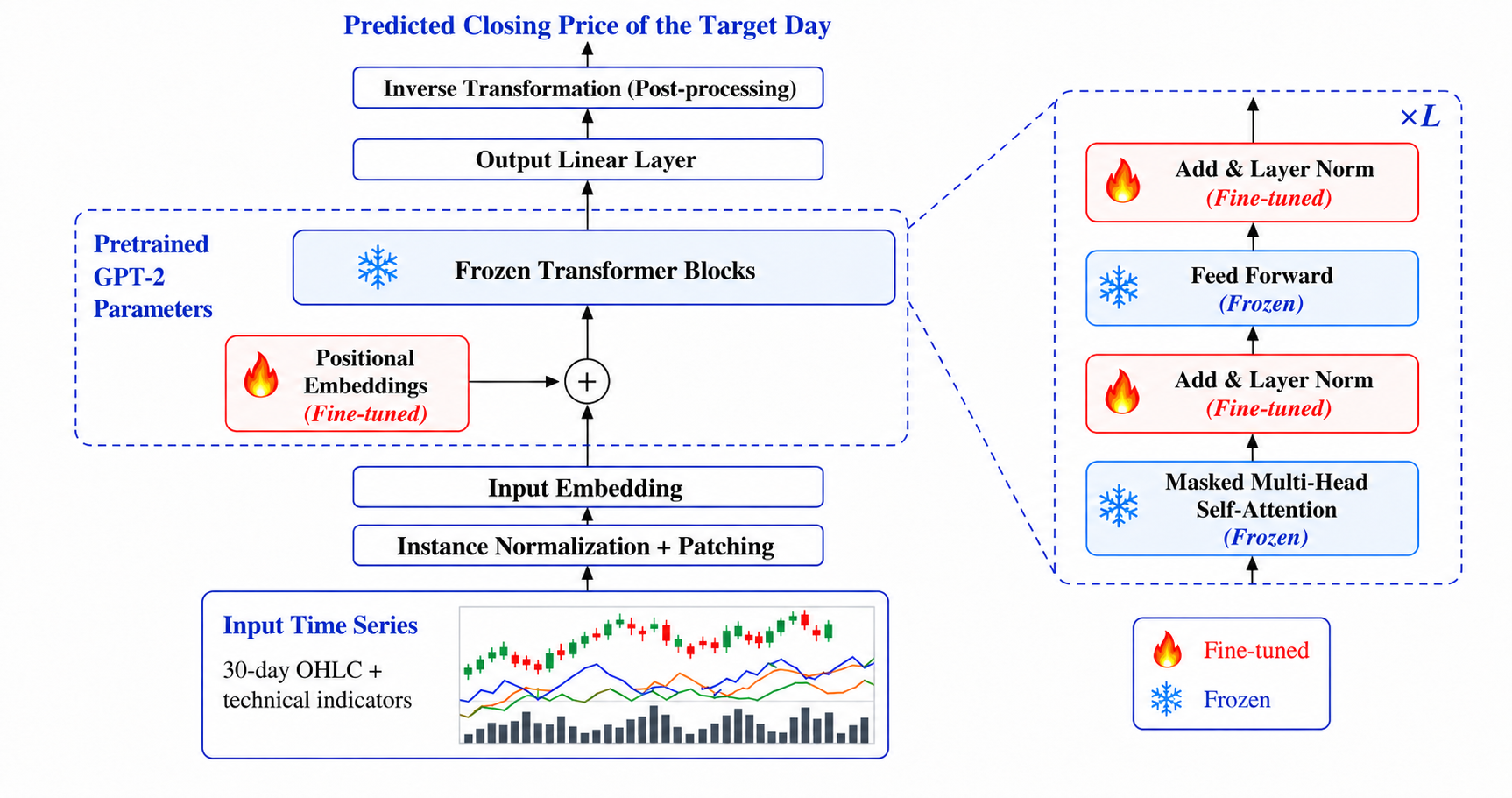}
\caption{Architecture of the GPT-2-based stock prediction model. The input time series is first normalized and patched, then transformed into input embeddings and combined with positional embeddings. The resulting representation is processed by the pretrained GPT-2 Transformer blocks, where most parameters are frozen while positional embeddings and layer normalization parameters are fine-tuned. The output linear layer predicts the normalized closing price of the target day, which is transformed back to the original price scale through inverse transformation.}
\label{fig:architecture}
\end{figure*}

\subsection{Direction-Aware Multi-Task Loss}
We extend the learning objective of FPT in order to consider not only numerical prediction accuracy but also the direction of daily price movement. The primary prediction target is the closing price of the target day. Therefore, we use the Symmetric Mean Absolute Percentage Error (SMAPE), which measures the relative prediction error between the predicted closing price and the actual closing price \cite{ref7}. In this study, SMAPE is defined without percentage scaling as follows:
\begin{equation}
\mathrm{SMAPE} = \frac{1}{n}\sum_{i=1}^{n}\frac{|C_i-\hat{C}_i|}{|C_i|+|\hat{C}_i|+\epsilon},
\end{equation}
where $C_i$ denotes the actual closing price, $\hat{C}_i$ denotes the predicted closing price, $n$ is the number of samples in a batch, and $\epsilon$ is a small constant used to avoid division by zero.

Since trading decisions often depend on whether the closing price is expected to be higher or lower than the opening price, we additionally consider the direction of daily price movement in the learning objective. The actual and predicted returns relative to the opening price are defined as
\begin{equation}
r_i = \frac{C_i-O_i}{|O_i|+\epsilon},
\end{equation}
\begin{equation}
\hat{r}_i = \frac{\hat{C}_i-O_i}{|O_i|+\epsilon}.
\end{equation}
Here, $O_i$ denotes the opening price of the $i$-th sample, $C_i$ denotes the actual closing price, $\hat{C}_i$ denotes the predicted closing price, and $\epsilon$ is a small constant used to avoid division by zero. If $r_i$ and $\hat{r}_i$ have the same sign, the predicted direction is regarded as correct. A straightforward way to incorporate this idea into the loss function is to directly penalize mismatches between the signs of $r_i$ and $\hat{r}_i$. However, such a direct DMA-based penalty requires an indicator function or a sign function, which is non-differentiable. As a result, it is not suitable for stable gradient-based optimization, because it does not provide smooth gradient information to the model.

Therefore, this study introduces a differentiable soft approximation of the direction mismatch. The proposed direction-aware multi-task loss replaces the hard binary comparison with a smooth approximation of the sign of the price movement. The actual and predicted returns are first transformed using the hyperbolic tangent function as follows:
\begin{equation}
s_i = \tanh(k_s r_i),
\end{equation}
\begin{equation}
\hat{s}_i = \tanh(k_s \hat{r}_i),
\end{equation}
where $k_s$ controls the sharpness of the soft sign approximation. The function $\tanh(k_s x)$ behaves like a differentiable approximation of the sign function. When the return is sufficiently positive, the value approaches $+1$, whereas when the return is sufficiently negative, the value approaches $-1$. When the return is close to zero, the value becomes close to 0.

Using these soft signs, the direction mismatch penalty is computed as
\begin{equation}
p_i = \sigma(-k_p s_i\hat{s}_i),
\end{equation}
where $\sigma(\cdot)$ denotes the sigmoid function and $k_p$ controls the sharpness of the penalty. The product $s_i\hat{s}_i$ becomes positive when the actual and predicted directions are consistent, and negative when they are inconsistent. Therefore, this formulation assigns a small penalty to directionally correct predictions and a large penalty to directionally incorrect predictions in a differentiable manner. In addition, when the predicted closing price stays close to the opening price, $\hat{s}_i$ becomes close to 0, and the penalty takes an intermediate value around 0.5. Therefore, the direction-aware multi-task loss is expected to discourage ambiguous predictions around the opening price, where even a small numerical error can change the predicted direction.

The direction-aware multi-task loss is then defined as
\begin{equation}
L_{\mathrm{multi}} = \mathrm{SMAPE} + \alpha\cdot\frac{1}{n}\sum_{i=1}^{n}p_i.
\end{equation}
Here, $\alpha$ is a hyperparameter that controls the relative weight of the direction-aware penalty term.

\section{Experimental Setup}
\subsection{Dataset and Data Split}
The dataset used in this study consists of daily Nikkei 225 index data from January 4, 1989 to February 20, 2026. The dataset contains daily open, high, low, and close prices. Technical indicators are computed from these OHLC values. The dataset is divided into training, validation, and test sets in chronological order so that future information is not used during model training. The training period ends on January 9, 2018, the validation period spans from January 10, 2018 to January 8, 2020, and the test period spans from January 9, 2020 to February 20, 2026. After computing the technical indicators, rows containing missing values caused by rolling-window calculations are removed. This chronological split is adopted because stock price data are time series data, and randomly shuffling the dataset would introduce future information into the training process.

\subsection{Compared Models}
This study compares the GPT-2-based forecasting models with two representative time series forecasting models: LSTM and PatchTST.

\subsubsection{LSTM}
Long Short-Term Memory (LSTM) is a recurrent neural network architecture designed to model sequential data. Conventional recurrent neural networks often suffer from vanishing or exploding gradient problems when learning long-term dependencies. LSTM addresses this issue by introducing gating mechanisms, including input, forget, and output gates, which control the flow of information through the memory cell \cite{ref8}. In this study, LSTM is used as a representative recurrent baseline model for stock price prediction \cite{ref9}.

\subsubsection{PatchTST}
PatchTST is a Transformer-based model designed specifically for time series forecasting by dividing the input time series into multiple patches and treating each patch as a token. This patching mechanism reduces the effective input length and allows the model to capture local temporal patterns more efficiently \cite{ref11}. In addition, PatchTST adopts a channel-independent design, in which each variable is processed separately while sharing the same model parameters. This design helps the model learn temporal representations from multivariate time series while avoiding excessive mixing of heterogeneous variables.

\subsubsection{GPT-2-based Models}
The GPT-2-based model architecture and the direction-aware multi-task loss have already been described in Section III-C. To investigate the influence of pretrained model size on stock price prediction performance, three GPT-2 variants are evaluated: GPT-2, GPT-2-medium, and GPT-2-large. These variants share the same Transformer-based architecture but differ in model scale, including the number of Transformer layers, hidden dimension, number of attention heads, and number of parameters. Table II summarizes the model-size configurations used in this study.

\begin{table}[t]
\caption{GPT-2 VARIANTS USED IN THIS STUDY}
\label{tab:gpt2variants}
\centering
\begin{tabular}{lrrrr}
\toprule
Model & Layers & Hidden Dim. & Heads & Params \\
\midrule
GPT-2 & 12 & 768 & 12 & 124M \\
GPT-2 Medium & 24 & 1024 & 16 & 355M \\
GPT-2 Large & 36 & 1280 & 20 & 774M \\
\bottomrule
\end{tabular}
\end{table}

For each variant, the task-specific input and output layers are adjusted to match the hidden dimension of the selected GPT-2 backbone. Since GPT-2 was released in February 2019, before the beginning of the test period from January 9, 2020 to February 20, 2026, the pretrained backbone itself was not exposed to the test-period stock price data, supporting a fair evaluation setting.

\subsection{Hyperparameter Settings}
The maximum number of training epochs is set to 500 for all experiments. To prevent overfitting, early stopping is applied based on validation performance, and the patience is set to 100.

The learning rate and batch size are selected through a grid search. The candidate learning rates are $2\times10^{-5}$, $2\times10^{-4}$, $2\times10^{-3}$, and $2\times10^{-2}$, and the candidate batch sizes are 16, 32, 64, 128, and 256. For each model, input feature setting, and loss function, the configuration with the lowest validation RMSE is selected for the final evaluation. For the direction-aware multi-task loss, the sharpness parameters were fixed at $k_s=100$ and $k_p=10$ in all experiments.

The LSTM and PatchTST models are evaluated under the same three input feature settings. The LSTM model first projects the input sequence to 16 dimensions and then processes it using a single-layer LSTM with a hidden size of 1000. The PatchTST model is configured with a patch length of 16, a stride of 8, three encoder layers, 16 attention heads, a model dimension of 128, and a feed-forward dimension of 256. For both baseline models, the Adam optimizer and mean squared error (MSE) loss are used.

For transparency, Table III reports the selected hyperparameter configurations for the GPT-2-based experiments discussed in the main analysis.

\begin{table}[t]
\caption{SELECTED HYPERPARAMETER CONFIGURATIONS FOR GPT-2-BASED EXPERIMENTS}
\label{tab:hyperparams}
\centering
\begin{tabular}{llllr}
\toprule
Loss & Model & Input & LR & Batch \\
\midrule
SMAPE & GPT-2 & Open & 0.02 & 32 \\
Multi-task ($\alpha=0.6$) & GPT-2 & Open & 0.02 & 32 \\
\bottomrule
\end{tabular}
\end{table}

\subsection{Evaluation Metrics}
To evaluate prediction performance, this study uses regression metrics, directional accuracy, and trading simulation metrics. RMSE and $R^2$ score are used to evaluate numerical closing price prediction accuracy, while DMA evaluates whether the model correctly predicts the direction of daily price movement. In addition, we incorporate a simplified same-day trading simulation into the evaluation framework and use Total Return and Win Rate to assess trading-oriented performance.

\subsubsection{RMSE}
RMSE measures the average magnitude of the prediction error in the original price scale. It is defined as follows:
\begin{equation}
\mathrm{RMSE}=\sqrt{\frac{1}{n}\sum_{i=1}^{n}(C_i-\hat{C}_i)^2},
\end{equation}
where $C_i$ and $\hat{C}_i$ denote the actual and predicted closing prices, respectively, and $n$ denotes the number of samples.

\subsubsection{$R^2$ Score}
The $R^2$ score evaluates how well the predicted values explain the variance of the actual closing prices. It is defined as follows:
\begin{equation}
R^2=1-\frac{\sum_{i=1}^{n}(C_i-\hat{C}_i)^2}{\sum_{i=1}^{n}(C_i-\bar{C})^2},
\end{equation}
where $\bar{C}$ denotes the mean of the actual closing prices.

\subsubsection{Direction Matching Accuracy}
Direction Matching Accuracy (DMA) evaluates whether the model correctly predicts the direction of daily price movement relative to the opening price. For each trading day, the predicted direction is determined by comparing the predicted closing price with the opening price, and the actual direction is determined by comparing the actual closing price with the opening price.

\subsubsection{Trading Simulation}
To evaluate trading-oriented usefulness, this study conducts a simplified same-day trading simulation. A position is opened at the opening price and closed at the closing price of the same trading day. The trading position is determined as follows:
\begin{equation}
\mathrm{Position}_t=
\begin{cases}
\mathrm{Long}, & (\hat{C}_t>O_t),\\
\mathrm{Short}, & (\hat{C}_t<O_t),\\
\mathrm{No\ Trade}, & (\hat{C}_t=O_t).
\end{cases}
\end{equation}
The daily profit and loss is defined as
\begin{equation}
\mathrm{PnL}_t=
\begin{cases}
C_t-O_t, & (\mathrm{Long}),\\
O_t-C_t, & (\mathrm{Short}),\\
0, & (\mathrm{No\ Trade}).
\end{cases}
\end{equation}
Following a simplified fixed-investment evaluation setting, a fixed reference capital of 1,000,000 JPY is assigned to each trading day. Let $N$ denote the number of trading days and $\mathrm{PnL}=\sum_{t=1}^{N}\mathrm{PnL}_t$ denote the total profit and loss over the evaluation period. The Total Return is defined as follows:
\begin{equation}
\mathrm{Total\ Return}=\frac{\mathrm{PnL}}{1,000,000\times N}\times100.
\end{equation}
The Win Rate is defined as follows:
\begin{equation}
\mathrm{Win\ Rate}=\frac{N_{\mathrm{win}}}{N_{\mathrm{trade}}}\times100,
\end{equation}
where $N_{\mathrm{win}}$ and $N_{\mathrm{trade}}$ denote the number of winning trades and the total number of executed trades, respectively. A winning trade is defined as a trade that generates a positive profit and loss, namely $\mathrm{PnL}_t>0$. Thus, a long trade is counted as a winning trade when $C_t>O_t$, whereas a short trade is counted as a winning trade when $C_t<O_t$. This simulation does not consider transaction costs, slippage, or position size constraints.

\section{Results and Discussion}
Table IV summarizes the performance of GPT-2-based models trained with the standard SMAPE loss. As shown in Table IV, GPT-2 with the Open-only input achieved the best regression performance under the standard SMAPE loss, with the lowest RMSE of 322.038 and the highest $R^2$ score of 0.99825. In contrast, adding OHLC features or technical indicators did not improve performance; for example, the RMSE of GPT-2 increased to 394.300 with OHLC input and 466.976 with OHLC with technical indicators. DMA remained close to 50\% in most settings, indicating that strong regression performance did not directly lead to accurate directional prediction. The simplified trading simulation also showed only limited profitability, with the highest Total Return of 0.01880\% obtained by GPT-2 Medium with the Open-only input.

\begin{table*}[t]
\caption{PERFORMANCE OF GPT-2-BASED MODELS WITH SMAPE LOSS}
\label{tab:smape}
\centering
\begin{tabular}{llrrrrr}
\toprule
Model & Input & RMSE & $R^2$ & DMA (\%) & Return (\%) & Win Rate (\%) \\
\midrule
GPT-2 & Open & 322.038 & 0.99825 & 51.125 & 0.01210 & 50.9338 \\
GPT-2 & OHLC & 394.300 & 0.99738 & 47.239 & -0.02715 & 46.9816 \\
GPT-2 & OHLC + Indicators & 466.976 & 0.99633 & 46.898 & -0.08543 & 46.2665 \\
GPT-2 Medium & Open & 325.153 & 0.99822 & 50.443 & 0.01880 & 50.0541 \\
GPT-2 Medium & OHLC & 397.141 & 0.99734 & 49.421 & 0.00275 & 49.2441 \\
GPT-2 Medium & OHLC + Indicators & 444.507 & 0.99667 & 46.967 & -0.08449 & 46.3450 \\
GPT-2 Large & Open & 324.727 & 0.99822 & 49.352 & 0.01307 & 48.6911 \\
GPT-2 Large & OHLC & 406.358 & 0.99722 & 48.330 & -0.02723 & 48.0570 \\
GPT-2 Large & OHLC + Indicators & 419.170 & 0.99704 & 47.512 & -0.06214 & 46.7988 \\
\bottomrule
\end{tabular}
\end{table*}

Table V summarizes the performance of GPT-2-based models trained with the direction-aware multi-task loss. As shown in Table V, the direction-aware multi-task loss achieved regression performance comparable to the standard SMAPE loss. GPT-2 Large with the Open-only input achieved the lowest RMSE of 322.834 under the direction-aware multi-task loss, which was close to the best RMSE of 322.038 obtained with the standard SMAPE loss. At the same time, GPT-2 with the Open-only input improved DMA from 51.125\% to 52.2836\% and increased the Win Rate from 50.9338\% to 52.4306\%. These results indicate that the proposed direction-aware multi-task loss can incorporate directional information into training without sacrificing numerical prediction accuracy, leading to improved directional and trading-oriented performance.

\begin{table*}[t]
\caption{PERFORMANCE OF GPT-2-BASED MODELS WITH DIRECTION-AWARE MULTI-TASK LOSS ($\alpha=0.6$)}
\label{tab:multitask}
\centering
\begin{tabular}{llrrrrr}
\toprule
Model & Input & RMSE & $R^2$ & DMA (\%) & Return (\%) & Win Rate (\%) \\
\midrule
GPT-2 & Open & 325.313 & 0.99824 & 52.2836 & 0.03667 & 52.4306 \\
GPT-2 & OHLC & 400.406 & 0.99730 & 47.7846 & -0.04291 & 47.5196 \\
GPT-2 & OHLC + Indicators & 436.188 & 0.99679 & 46.8984 & -0.10232 & 45.8537 \\
GPT-2 Medium & Open & 327.406 & 0.99819 & 48.4663 & 0.00666 & 48.4340 \\
GPT-2 Medium & OHLC & 394.505 & 0.99738 & 47.9891 & -0.05514 & 47.5593 \\
GPT-2 Medium & OHLC + Indicators & 444.179 & 0.99668 & 47.4438 & -0.07806 & 46.8705 \\
GPT-2 Large & Open & 322.834 & 0.99824 & 51.6019 & 0.05374 & 51.5901 \\
GPT-2 Large & OHLC & 387.698 & 0.99747 & 49.4206 & -0.02714 & 49.0463 \\
GPT-2 Large & OHLC + Indicators & 457.567 & 0.99647 & 47.0348 & -0.10438 & 45.6172 \\
\bottomrule
\end{tabular}
\end{table*}

\subsection{Comparison with LSTM and PatchTST}
This subsection compares the representative GPT-2-based model with LSTM and PatchTST. For the GPT-2-based model, GPT-2 with the Open-only input trained using the standard SMAPE loss is used as the representative setting, because the standard SMAPE loss is closer to the regression-based training objectives used for LSTM and PatchTST than the proposed direction-aware multi-task loss. Table VI summarizes the comparison under the Open-only input setting.

\begin{table}[t]
\caption{COMPARISON WITH BASELINE MODELS UNDER OPEN-ONLY INPUT}
\label{tab:baselinecompare}
\centering
\begin{tabular}{lrrr}
\toprule
Model & RMSE & $R^2$ & DMA (\%) \\
\midrule
GPT-2-based & 322.0380 & 0.998250 & 51.1250 \\
LSTM & 564.3703 & 0.994633 & 47.2715 \\
PatchTST & 533.7192 & 0.993532 & 47.6563 \\
\bottomrule
\end{tabular}
\end{table}

As shown in Table VI, the GPT-2-based model achieved the best performance among the three models in terms of RMSE, $R^2$ score, and DMA. This result suggests that the GPT-2-based approach can be effective for numerical closing price prediction under the Open-only input setting. In addition, the GPT-2-based model achieved a DMA of 51.125\%, whereas LSTM and PatchTST achieved 47.2715\% and 47.6563\%, respectively, indicating that the GPT-2-based model also showed better directional prediction performance than the baseline models.

For additional analysis, Table VII summarizes the performance of LSTM and PatchTST across all input feature settings. As shown in Table VII, adding OHLC features and technical indicators did not improve the regression performance of LSTM and PatchTST. This tendency is consistent with the GPT-2-based results, where additional input features did not necessarily improve same-day closing price prediction.

\begin{table}[t]
\caption{PERFORMANCE OF BASELINE MODELS ACROSS INPUT FEATURE SETTINGS}
\label{tab:baselinesall}
\centering
\begin{tabular}{llrrr}
\toprule
Metric / Model & & Open & OHLC & OHLC + Indicators \\
\midrule
\multirow{2}{*}{RMSE} & LSTM & 564.3703 & 652.9132 & 923.3470 \\
& PatchTST & 533.7192 & 656.3120 & 747.2044 \\
\midrule
\multirow{2}{*}{$R^2$ Score} & LSTM & 0.994633 & 0.992817 & 0.985635 \\
& PatchTST & 0.993532 & 0.992255 & 0.989071 \\
\midrule
\multirow{2}{*}{DMA (\%)} & LSTM & 47.2715 & 47.6126 & 48.3629 \\
& PatchTST & 47.6563 & 47.5962 & 47.3611 \\
\bottomrule
\end{tabular}
\end{table}

\subsection{Discussion}
The experimental results provide several important findings. First, the Open-only input setting achieved the best regression performance among the GPT-2-based models. This suggests that the opening price of the target day is highly informative for same-day closing price prediction, because the opening price is available at prediction time and the closing price is generally close to the opening price compared with the long-term price scale.

Second, adding OHLC features and technical indicators did not necessarily improve prediction performance. One possible reason is that many technical indicators are derived from the original OHLC values and may contain redundant information. In addition, financial time series are highly noisy, and adding many indicators may increase the complexity of the learning problem without providing sufficiently useful information for generalization.

Third, the model size did not show a consistent positive effect. GPT-2-medium and GPT-2-large did not consistently outperform the base GPT-2 model, suggesting that simply increasing the size of the pretrained language model does not necessarily improve stock price prediction performance.

Finally, the direction-aware multi-task loss improved DMA and trading-oriented metrics while maintaining regression performance comparable to the standard SMAPE loss. This suggests that incorporating directional information into the learning objective is useful for improving not only numerical prediction but also directional and trading-oriented performance.

\section{Conclusion and Future Work}
In this study, we proposed a GPT-2-based stock price prediction framework for the Nikkei 225 index based on the Frozen Pretrained Transformer (FPT) approach. In adapting GPT-2 to stock price prediction, we focused on the problem that high numerical prediction accuracy does not necessarily lead to accurate prediction of price movement direction. To address this issue, we introduced a direction-aware multi-task loss that considers both closing price regression and directional prediction. In addition, to evaluate whether the predicted direction is useful from a trading-oriented perspective, we developed evaluation metrics based on a simplified same-day trading simulation. The experimental results showed that the FPT-based model achieved higher stock price prediction accuracy than LSTM and PatchTST. The results also showed that the proposed direction-aware multi-task loss improved DMA while maintaining regression accuracy. Finally, the comparison among input feature settings showed that the Open-only input setting was sufficient for this same-day closing price prediction task, and that adding technical indicators did not necessarily improve prediction performance.

Several directions remain for future work. First, since many technical indicators are computed from the same OHLC values, simply adding price-derived indicators may only increase input redundancy. Therefore, future work should consider combining numerical market data with textual data, such as financial news and market reports. Second, the trading simulation should be extended to a more realistic setting. The current simulation is based on a simplified same-day trading rule and does not consider practical trading factors such as transaction costs, slippage, and position sizing. Therefore, future work should incorporate these factors and evaluate the model from a more practical perspective. Third, more effective methods for adapting GPT-2 to financial time series should be explored. Instead of simply increasing the model size, techniques such as partial fine-tuning and low-rank adaptation may improve prediction performance while reducing computational cost and overfitting.


\begin{thebibliography}{00}
\bibitem{ref1} A. A. Adebiyi, A. O. Adewumi, and C. K. Ayo, ``Comparison of ARIMA and artificial neural network models for stock price prediction,'' \textit{Journal of Applied Mathematics}, vol. 2014, 2014.
\bibitem{ref2} W. Jiang, ``Applications of deep learning in stock market prediction: Recent progress,'' \textit{Expert Systems with Applications}, Dec. 2021.
\bibitem{ref3} O. B. Sezer, M. U. Gudelek, and A. M. Ozbayoglu, ``Financial time series forecasting with deep learning: A systematic literature review: 2005--2019,'' \textit{Applied Soft Computing}, May 2020.
\bibitem{ref4} W. Bao et al., ``Data-driven stock forecasting models based on neural networks: A review,'' \textit{Information Fusion}, Jan. 2025.
\bibitem{ref5} M. M. Kumbure, C. Lohrmann, P. Luukka, and J. Porras, ``Machine learning techniques and data for stock market forecasting: A literature review,'' \textit{Expert Systems with Applications}, Jul. 2022.
\bibitem{ref6} A. Vaswani et al., ``Attention is all you need,'' in \textit{Proc. 31st Int. Conf. Neural Information Processing Systems}, Dec. 2017.
\bibitem{ref7} T. Zhou, P. Niu, X. Wang, L. Sun, and R. Jin, ``One fits all: Power general time series analysis by pretrained LM,'' in \textit{Proc. 37th Int. Conf. Neural Information Processing Systems}, Dec. 2023.
\bibitem{ref8} S. Hochreiter and J. Schmidhuber, ``Long short-term memory,'' \textit{Neural Computation}, vol. 9, no. 8, pp. 1735--1780, 1997.
\bibitem{ref9} H. N. Bhandari, R. Rimal, A. Pokharel, K. R. Khatri, N. Kumar, and A. P. Ojha, ``Predicting stock market index using LSTM,'' \textit{Machine Learning with Applications}, vol. 9, 2022.
\bibitem{ref10} H. Zhou, S. Zhang, J. Peng, S. Zhang, J. Li, H. Xiong, and W. Zhang, ``Informer: Beyond efficient Transformer for long sequence time-series forecasting,'' in \textit{Proc. AAAI Conf. Artificial Intelligence}, vol. 35, no. 12, pp. 11106--11115, 2021.
\bibitem{ref11} Y. Nie, N. H. Nguyen, P. Sinthong, and J. Kalagnanam, ``A time series is worth 64 words: Long-term forecasting with transformers,'' 2022, arXiv:2211.14730.
\bibitem{ref12} S. Wang, T. Ji, L. Wang, Y. Sun, S.-C. Liu, A. Kumar, and C.-T. Lu, ``StockTime: A time series specialized large language model architecture for stock price prediction,'' arXiv:2409.08281, 2024.
\bibitem{ref13} T. Guo and E. Hauptmann, ``Fine-tuning large language models for stock return prediction using newsflow,'' in \textit{Proc. 2024 Conference on Empirical Methods in Natural Language Processing: Industry Track}, pp. 1028--1045, 2024.
\bibitem{ref14} J. J. Murphy, \textit{Technical Analysis of the Financial Markets}. New York, NY, USA: New York Institute of Finance, 1999.
\end{thebibliography}
\end{document}